\documentclass[%
 reprint,
 superscriptaddress,
 amsmath,amssymb,
 aps,
 prx,
 floatfix,
 nofootinbib
]{revtex4-2}

\usepackage{graphicx}
\usepackage{verbatim}
\usepackage[version=4]{mhchem}
\usepackage[dvipsnames]{xcolor}
\usepackage{physics}
\usepackage[normalem]{ulem}
\usepackage{pdfpages}
\usepackage{pgffor}
\usepackage{multirow}
\usepackage{bm}
\usepackage{booktabs}
\usepackage{xr}
\usepackage{color}
\usepackage{booktabs}
\usepackage{xr}
\usepackage{xr-hyper}
\usepackage[colorlinks=true, linkcolor=black, citecolor=black, urlcolor=black, filecolor=black]{hyperref}
\let\originalparagraph\paragraph
\makeatletter
\def\paragraph{\@startsection{paragraph}{4}{\z@}%
  {1em \@plus 0.5em \@minus 0.2em}%
  {-1em}%
  {\normalfont\small\bfseries}}
\makeatother
  
\makeatletter
\AtBeginDocument{\let\LS@rot\@undefined}
\makeatother
\begin{document}
\newcommand{\bxi}{\boldsymbol{\xi}}
\newcommand{\bphii}{\boldsymbol{\Phi}}
\newcommand{\bx}{\mathbf{x}}
\newcommand{\bh}{\mathbf{h}}
\newcommand{\bz}{\mathbf{z}}
\newcommand{\br}{\mathbf{r}}
\newcommand{\gFF}{\texttt{graFFa}}
\newcommand{\gBOND}{\texttt{grappa-bonded}}
\newcommand{\sol}{\prime}
\title{Physics-informed learning of molecular mechanics force fields from first principles}
\author{Berkay G\"unes}
\affiliation{Max Planck Institute for Polymer Research, 55128 Mainz, Germany} 
\affiliation{Heidelberg University, 69117 Heidelberg, Germany}

\author{Leif Seute}
\affiliation{Max Planck Institute for Polymer Research, 55128 Mainz, Germany} 

\author{Jigyasa Nigam}
\email{jnigam@flatironinstitute.org}
\affiliation{Initiative for Computational Catalysis, Flatiron Institute, New York, 10010 NY, United States}

\author{Frauke Gr\"ater}
\email{graeter@mpip-mainz.mpg.de}
\affiliation{Max Planck Institute for Polymer Research, 55128 Mainz, Germany} 
\affiliation{Heidelberg University, 69117 Heidelberg, Germany}

\date{\today}
\begin{abstract}
\noindent
Classical force fields (FFs) are the workhorse for large-scale simulations. They are defined by parameters such as partial charges, Lennard-Jones (LJ) radii and well depths, and atom-type dependent constants describing bonded interactions. Machine learning (ML) has further improved the accuracy of FFs by predicting bonded parameters from molecular environments, but these are typically combined with empirical nonbonded parameters, which limits the accuracy and transferability of MLFFs.
Learning both bonded and nonbonded parameters simultaneously from quantum-mechanical (QM) reference data is challenging because different parameter combinations can reproduce similar energy surfaces but encode different physical interactions, thus compromising transferability. In this work, we introduce \gFF{} which learns bonded and nonbonded interactions simultaneously from ab initio reference data, and show how physically motivated regularization can resolve the parameter non-uniqueness. We show that our model can be efficiently adapted to solvation environments through physics-informed corrections on parsimonious reference data. The resulting model recovers accurate electric response observables and statistical properties, including hydration free energies of the FreeSolv benchmark, reproduces experimental backbone NMR couplings of small peptides, and transfers to large biomolecules such as proteins.
\end{abstract}

\maketitle
\section{Introduction}
Molecular simulations of systems composed of millions of atoms spanning timescales from nanoseconds to milliseconds have enabled numerous advances across drug discovery, biomedical engineering and materials science~\cite{shaw2010atomic, borhani2012future, shibuta2017heterogeneity, morawietz2021machine, noe2020machine}. Such simulations require force fields that are both computationally efficient and sufficiently accurate to describe the potential energies and forces throughout the dynamics. Recent advances in atomistic modeling and deep learning have enabled machine learning interatomic potentials (MLIPs) that predict energies and forces directly from three-dimensional molecular configurations with near ab initio accuracy \citep{bartok2010gaussian, smith2017ani, batatia2023macehigherorderequivariant, batzner2023nequip, mazitov2025pet, lysogorskiy2026graph}. While MLIPs are orders of magnitude faster than quantum mechanical (QM) calculations, their computational cost remains prohibitive for large-scale systems and long timescales~\cite{Unke21, wang2025design}. Classical molecular mechanics (MM) offers a more favorable cost-accuracy trade-off and continues to be widely used to drive these simulations \citep{morado2023does, 10.1021/ct9000685, 10.1371/journal.pcbi.1005659, 10.1021/ct400314y}. 
In MM, the Born-Oppenheimer potential energy of an atomic configuration comprising $N$ atoms $\mathbf{x} = \{\br_i, Z_i\}_{i=1}^N$ with atomic positions $\br_i$ and types $Z_i$, is approximated as a sum of physical contributions,
\begin{multline}
    \label{eq:mm_functional}
    \begin{aligned}
    E_{\text{MM}}(\mathbf{x}, \boldsymbol{\Phi}) & 
    = E_\text{bonded}(\mathbf{x}, \boldsymbol{\Phi}_{\text{b}}) + E_\text{nonbonded}(\mathbf{x}, \boldsymbol{\Phi}_{\text{nb}})\\
    &= U_{\text{bonds}} + U_{\text{angles}} + U_{\text{dihedrals}}
    \end{aligned} \\+  U_{\text{Coulomb}} + U_{\text{vdW}}
\end{multline}
where $\boldsymbol{\Phi} = \{\boldsymbol{\Phi}_{\text{b}}, \boldsymbol{\Phi}_{\text{nb}}\}$ represents the set of force field parameters.  $E_\text{bonded}(\mathbf{x}, \boldsymbol{\Phi}_{\text{b}})$ constitutes \emph{bonded} interactions composed of contributions from distances, angles, and dihedrals. $E_\text{nonbonded}(\mathbf{x}, \boldsymbol{\Phi}_{\text{nb}})$ represents the \emph{nonbonded} interactions~\cite{Hagler2019, DBLP:journals/jcamd/Hagler19} comprising van der Waals (vdW) (typically the 12-6 Lennard-Jones~\citep{723ed04a-9dcc-30ee-832b-e24d0998621e}) and long-range Coulomb interactions. Traditionally, the parameters of these effective potentials are refined empirically and tabulated for different classes of molecules.

Recently, graph-based machine-learning frameworks~\citep{espaloma2022, 10.1039/d4sc00690a, grappa2025, 10.1021/acs.jctc.3c01421, D4SC06640E, Zheng_2026, Pl__2023} have enabled machine learned molecular mechanics force fields (MLFF) that predict bonded parameters ($\boldsymbol{\Phi}_{\text{b}}$) directly from reference energies and forces, or model environmental polarization~\cite{song2025nepoip}. However, these models still rely on external, empirical nonbonded parameters ($\boldsymbol{\Phi}_{\text{nb}}$) which limits their ability to generalize across configurations. For instance, partial charges are typically derived from computationally expensive semi-empirical methods such as AM1-BCC~\citep{am1bcc2002} or by partitioning the electron density using methods such as MBIS~\citep{mbis2016}. Lennard-Jones (vdW) parameters, on the other hand, are assigned using rigid, curated typing rules inherited from legacy force fields including GAFF~\citep{gaff2004} and OpenFF~\cite{openff_wang2024}. 
Recent works~\citep{Zheng_2026,dick2026penneenablingquantummechanicalaccuracy,blanco2026training} have begun to address these limitations by learning bonded and nonbonded parameters together from molecular configurations, either by supervising both classes of parameters against reference values or treating the corresponding contributions to the total energy as ML targets.

In the following, we introduce \gFF{} (\emph{Graph Attention Force Field for All interactions}), a \emph{unified} end-to-end approach that learns both bonded and nonbonded MM parameters from ab initio reference data. Instead of targeting each parameter or energy contribution independently, we train the model directly against total QM energies and atomic forces, allowing all components of the force field to be learned consistently. However, total energies and forces do not uniquely determine the decomposition in Eq.~\eqref{eq:mm_functional}. Different combinations of bonded, electrostatic, and van der Waals contributions can reproduce similar energies and forces but correspond to different underlying physical interactions. Thus, the model risks fitting the QM reference data without learning a parameterization that is physically meaningful or transfers reliably to new molecular environments~\citep{Unke21}. 

To address this challenge, we extend Grappa~\cite{grappa2025} (hereafter referred to as \gBOND), which has previously shown state-of-the-art performance in predicting bonded parameters.  
\gFF{} learns the MM parameters implicitly as it is trained only on QM energies and forces as well as physically motivated constraints on the electrostatic potential and the effective per-atom volume. 
We demonstrate that, even without explicit supervision of individual MM parameters, \gFF{} recovers the QM electrostatic potential with an accuracy comparable to electron density partitioning schemes at a much reduced cost. Using a two-stage training strategy, we show that a model that learns parameters from vacuum QM data can be refined to include solvation effects through a few additional learnable parameters. The resulting model enables accurate predictions of the hydration free energies and is transferable across chemical and configuration space.

\section{Methods}
We begin by making the dependence of the MM energy in Eq.~\eqref{eq:mm_functional} explicit by expanding $E_\text{MM}$ as, 
\begin{align}
\begin{split}
    E_{\text{MM}}(\mathbf{x}, \boldsymbol{\Phi}) 
    ={}& E_\text{bonded}(\mathbf{x}, \boldsymbol{\Phi}_{\text{b}}) 
    + \sum_{i<j} f^\text{C}_{ij}\, \frac{q_i q_j}{r_{ij}}\\
     &+ \sum_{i<j} f^\text{LJ}_{ij}\,4\epsilon_{ij}
\left[
\left(\frac{\sigma_{ij}}{r_{ij}}\right)^{12} -
\left(\frac{\sigma_{ij}}{r_{ij}}\right)^6
\right].
\end{split}
\label{eq:mm-energy-expanded}
\end{align}
where the sum is over unique pairs of atoms $i$, $j$ and $r_{ij} = \|\br_i - \br_j \|$ is the corresponding interatomic distance.
The nonbonded parameters, $\boldsymbol{\Phi}_\text{nb}$, comprise $q_i$, $\epsilon_{ij}$, and $\sigma_{ij}$, which correspond to the partial charges and Lennard-Jones well depth and particle separation at which $U_\text{LJ}$ is zero, while $f^C$ and $f^{LJ}$ are the scaling factors for the Coulomb and LJ energy contributions, respectively.
Our model builds on the \gBOND{} architecture~\citep{grappa2025}, which uses a graph attention network to predict $\boldsymbol{\Phi}_{\text{b}}$.
We retain this parameterization of bonded parameters, and extend it to predict the nonbonded parameters as described below. Note that, even though we predict these intermediate parameters, the model is trained on Eq.~\eqref{eq:mm-energy-expanded} and the corresponding forces per atom $\mathbf{F}_i = -\nabla_{\br_i} E(\bx, \boldsymbol{\Phi})$. 

\subsection{Prediction of atomic charges}\label{sec:method.charge}
\begin{figure*}
    \centering
    \includegraphics[width=\linewidth]{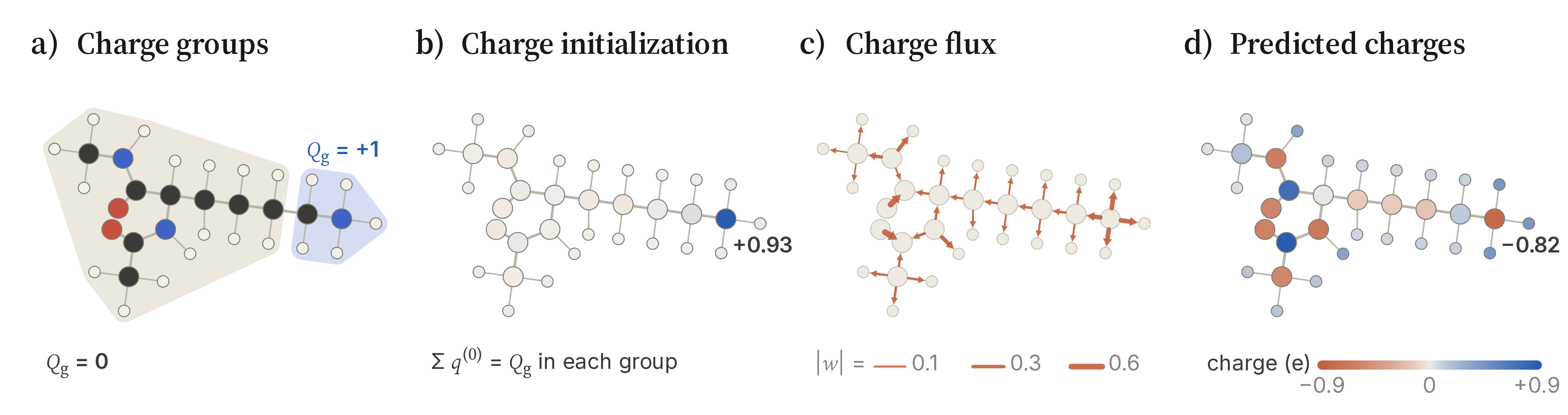}
    \caption{Illustration of the atomic charge prediction on Ac-Lys-NHMe (net charge $Q = +1$).
    a) The molecule (atoms colored by chemical species) is first partitioned into charge groups $g$, each with a charge $Q_g$ so that $\sum_g Q_g = Q$.
    b)~Initial atomic charges  $q_i^{(0)}$ are assigned from $Q_g$ (SI Sec.~\ref{si:model.charge_groups}). 
    c)~The initial charges are refined through bond charge fluxes (Eq.~\ref{eq:charge-flux}), indicated by the arrows. The direction of each arrow represents the flow of charge, and the width is proportional to the magnitude of the flux $|w|$.
    d)~The charges resulting from one initial plus two refinement steps described above are read out as the predicted charges ~$q_i$. Each atom is colored by its predicted charge.
    }
    \label{fig:charge-head}
\end{figure*}
To predict the electrostatic contribution to the nonbonded energy, the model must learn to assign a partial charge to each atom, such that the net molecular charge $Q_\text{tot}$ is conserved.  

\paragraph*{Chemically informed initial charges:}
Our model predicts atomic charges as corrections to their initial values, denoted by $q_i^{(t=0)}$ (or equivalently $q_i^{(0)}$). We first describe how these initial values are assigned, as this initialization determines how efficiently charges can be learned, since the subsequent corrections are predicted through local message passing. One way to assign $q_i^{(0)}$ is through a uniform distribution, i.e., $q_{i}^{(0)}=Q_{\text{tot}}/N$. However, this can be inefficient, especially for larger molecules, because recovering meaningful charges may require charges to be redistributed over long distances. Instead, we partition the molecule into charge groups $g$ which are sets of atoms with a specified integer-valued total charge $Q_g$, such that $\sum_g Q_g = Q_\text{tot}$. Within each group, the network learns how to distribute its assigned charge among the constituent atoms. Even groups with a net zero charge can have an implicit nonuniform distribution among atoms depending on their local environments. To avoid fitting to a particular charge group partitioning, we resample groups at each training step, using the entire molecule as one group, using formal charge units a quarter of the total steps each, or fragments generated by randomly cutting acyclic single bonds for half of the training steps.
More details of the charge-group assignment are provided in SI Sec.~\ref{si:model.charge_groups}.

\paragraph*{Learning charge transfer across bonds:}
The initial atomic charges are iteratively refined through $t=1,\ldots$,T message-passing steps (Fig.~\ref{fig:charge-head}). At each iteration, the model outputs charge flux between bonded atom pairs, $w_{ij}^{(t)}$, which denotes the charge transferred from atom $j$ to atom $i$. The fluxes are designed to be antisymmetric under the permutation of atom indices, $w_{ij}^{(t)} = -w_{ji}^{(t)},$ so that the total charge is always conserved. 
Following the classical Bond-Charge Increment (BCI)~\cite{MMFF94}, we compute the atomic charges using the flux predictions from all bonded neighbors of $i$ (denoted as $\mathcal{N}(i)$) as, 
\begin{equation}
\label{eq:bci}
q_i^{(t+1)} = q_i^{(t)} +\frac{1}{2} \sum_{j \in \mathcal{N}(i)}  \left (w_{ij}^{(t)} - w_{ji}^{(t)}\right).
\end{equation}
The initial charge fluxes $w_{ij}^{(t=0)}$ are computed using the latent atom embeddings ($\bh_i$) and initial charges of atoms $i$ and $j$ respectively, $\bz_{ij}^{(0)}=[\bh_i,\bh_j, q_i^{(0)}, q_j^{(0)}]$, from a multilayer perceptron (MLP)
\begin{equation}
\label{eq:charge-w}
    w_{ij}^{(0)} = \frac{1}{2}\bigl[\mathrm{MLP}^{(0)}(\bz^{(0)}_{ij}) - \mathrm{MLP}^{(0)}(\bz^{(0)}_{ji})\bigr],
\end{equation}
whereas subsequent time steps additionally condition the fluxes on the current atomic charge state $q_i^{(t)}$ and its local change $\Delta q_{i}^{(t)} = q_{i}^{(t)} - q_{i}^{(t-1)}$, as well as the change from initial values $\beta_{i}^{(t)} = q_{i}^{(t)} - q_{i}^{(0)}$. Denoting these inputs as $\bz_{ij}^{(t>0)} = [\bh_i, \bh_j, q_{i}^{(t)}, q_{j}^{(t)}, \Delta q_{i}^{(t)}, \Delta q_{j}^{(t)}, \beta_{i}^{(t)}, \beta_{j}^{(t)}]$, nonlinear activation as $\xi$, and element-wise product as $\odot$, the update for $t\geq 1$ can be written as,
\begin{align}
\label{eq:charge-flux}
\begin{split}
    w_{ij}^{(t)} ={}& \xi(\mathrm{MLP}_{\text{gate}}^{(t)}(\bh_i + \bh_j, \bh_i \odot \bh_j))\\
    &\times  \frac{1}{2}\bigl[\mathrm{MLP}^{(t)}(\bz_{ij}^{(t)}) - \mathrm{MLP}^{(t)}(\bz_{ji}^{(t)})\bigr].
\end{split}
\end{align}

The implementation is detailed in SI Sec.~\ref{si:model.charge_flux}.
The anti-symmetry of the charge fluxes enforces $\sum_i \Delta q_i^{(t)} = 0$ at every refinement step and maintains total charge conservation by construction, thus eliminating the need for post-hoc normalization or alternative charge equilibration~\citep{Rappe91, Gilson03}. Charge fluxes may cross the boundaries of charge groups $g$, meaning charges per group $Q_g$ are neither necessarily conserved nor remain integer-valued during training.

\subsection{Prediction of LJ parameters}
\label{sec:pred-lj}
For the van der Waals (vdW) term in Eq.~\ref{eq:mm-energy-expanded}, we also use a parameterization guided by physics.
Inspired by the Tkatchenko-Scheffler (TS-vdW) formalism~\cite{PhysRevLett.102.073005} for environment-dependent dispersion interactions and its extension in Ref.~\citenum{PhysRevLett.121.183401}, we predict atomic volume ratios $v_i = v_i^\text{eff}/v_i^\text{free}$ from the corresponding latent atomic representation $\bh_i$. $v_i$ unifies the interaction length and energy scale and maps to the LJ parameters through the scaling relations 
\begin{align}
\begin{split}
\alpha_i^\text{eff} = v_i\,\alpha_i^\text{free},\quad
C_{6,i}^\text{eff} = v_i^2\, C_{6,i}^\text{free}, \\[4pt]
\sigma_i = \frac{2\cdot 2.54\, (\alpha_i^\text{eff})^{1/7}}{2^{1/6}},\quad
\epsilon_i = \frac{C_{6,i}^\text{eff}}{4\sigma_i^6}.
\end{split}
\label{eq:ts-map}
\end{align}
The predicted volume ratio is constrained to be strictly positive using a scaled Exponential Linear Unit (ELU) activation on the network output for physical validity.

\paragraph*{Corrections for effective interactions:}
\label{sec:method.lj-supervision}
While the TS-vdW formalism provides a physically motivated initialization, the LJ parameters serve a broader role in our model. As they are combined with our point charge description of electrostatics, they must also compensate for contributions to the intermolecular interactions from polarization and charge penetration that are not explicitly included in Eq.~\eqref{eq:mm-energy-expanded}. Therefore, we allow the LJ parameters described above to be modified through learnable per-atom corrections to
\begin{align}
\begin{split}
\tilde{\sigma}_i &= \sigma_i \exp(\delta_i^{(\sigma)}),\\
\tilde{\epsilon}_i &= \epsilon_i \exp(\delta_i^{(\epsilon)}).
\end{split}
\label{eq:LJ-correction}
\end{align}
The offsets $\delta_i^{(\sigma)}$ and $\delta_i^{(\epsilon)}$ are expressed as fractional changes to their corresponding values derived from $v_i$, and the multiplicative exponential form ensures that the resulting LJ parameters remain positive. 
We find that correcting the effective interaction radius is particularly important for polar hydrogens. Consequently, our experiments fix $\delta_i^{(\epsilon)}$ to zero for all atoms but allow $\tilde{\sigma}_i$ to differ from $\sigma_i$ through a gating function described in Sec.~\ref{sec:regularize-lj}, if necessary. The model learns which hydrogen atoms require a $\sigma$ correction, and $\delta_i^{(\sigma)}$ is fixed to zero for all other atoms.

\subsection{Model training and physics-informed regularization}
\label{sec:method.regularization}
As previously described, optimizing only the QM energy and force errors can leave the energy decomposition underconstrained. We therefore introduce additional physical constraints to the training objective and define the loss function as,  
\begin{align}
    \mathcal{L} = \lambda_E \mathcal{L}_E + \lambda_\mathbf{F} \mathcal{L}_\mathbf{F} + \lambda_\text{ESP} \mathcal{L}_\text{ESP} + \mathcal{L}_{\text{LJ}},
    \label{eq:loss}
\end{align}
where $\mathcal{L}_E$ and $\mathcal{L}_\mathbf{F}$ are the Huber losses of the total MM energy and atomic forces relative to the QM references. $\mathcal{L}_\text{ESP}$ and $\mathcal{L}_{\text{LJ}}$ (Eq.~\eqref{eq:gate-loss}) regularize the predicted charges and LJ parameters as described below, and $\lambda$s determine the relative contribution of each term to the training loss (SI Sec.~\ref{si:model.hyperparameter}). 

\paragraph*{Regularizing charges through the electrostatic potential:}
\label{sec:esp-supervision}
In our formulation of the loss function above, we do not directly optimize the atomic charges predicted from Eq.~\eqref{eq:bci} against reference values, as this would make our model depend on a specific choice of the electron density partitioning scheme used to obtain these references. We instead constrain them by matching the electrostatic potential (ESP) they generate to the QM reference. For comparison against direct charge supervision, see SI Table.~\ref{tab:ablation-1}. 

The ESP is evaluated at grid points $\boldsymbol{\chi}$ distributed over a set of concentric shells surrounding the molecule, which are constructed following the Merz-Kollman scheme~\cite{Singh1984,Besler1990} and depend on $\bx$ implicitly. The loss on the ESP, $\mathcal{L}_\text{ESP}$, is then computed as 
\begin{align}
    \mathcal{L}_\text{ESP} =\frac{1}{N_{\boldsymbol{\chi}}} \sum_{\text{shell}} \sum_{j \in \text{shell}} \left( \frac{\tilde{V}_\text{ESP}({ \{\tilde{q}_i\}},\boldsymbol{\chi}_{j})-V_\text{ESP}(\boldsymbol{\chi}_j)}{\nu_{\text{shell}}}
\right)^2.
\label{eq:esp_loss}
\end{align}
where $\tilde{V}$, $V$ are the predicted and reference ESP and  $\{\tilde{q}_i\}$ is the set of predicted atomic charges. Note that unlike $\tilde{V}$, the reference ESP does not rely on point charges, but is computed directly from the electron density. Grid points $\boldsymbol{\chi}_j$ are sampled on four concentric shells using a Fibonacci lattice at 1.4, 1.6, 1.8, and 2 times the vdW radii around each atom, following conventional ESP fitting schemes~\citep{Besler1990, Bayly93}. Grid points that fall inside the concentric shell of another atom are excluded. The contribution from each grid point is normalized by $\nu_{\text{shell}}$, defined as the root mean square of the reference ESP over the corresponding shell, to compensate for the rapid decay of the ESP with distance. 

\paragraph*{Regularizing LJ parameters through the effective volume:}
\label{sec:regularize-lj}
As explained in Sec.~\ref{sec:pred-lj}, the LJ parameters are derived from the predicted effective volume ratios $\tilde{v}_i$ using Eq.~\eqref{eq:ts-map}. We supervise these predictions against reference volume ratios $v_i$ obtained by partitioning the QM electron density using an MSE loss, $\mathcal{L}(v)$. We introduce a correction (gating) to the reference volume ratios, following Eq.~\eqref{eq:LJ-correction}, which allows the model to deviate from this reference parameterization during training. The gate is initialized to zero (i.e.,  these corrections are initially omitted), and is regularized using a modified Huber loss on the resulting log-volume deviations,
\begin{align}
    \mathcal{L}_\text{gate}^{(a, \kappa)}(v_i) =
\begin{cases}
a^2 + 2\kappa a\,\big(|\Delta\ln v_i| - a\big), & |\Delta\ln v_i| \geq a,\\[2pt]
(\Delta\ln v_i)^2, & \text{otherwise},
\end{cases}
\label{eq:gate}
\end{align}
where $\Delta\ln v_i=\ln \tilde v_i-\ln v_i$, $a$ sets the threshold for the transition from quadratic to linear penalty, and $\kappa$ controls the slope of the loss beyond this threshold.  The hyperparameter settings for the model are reported in SI Table~\ref{tab:hyperparams-base}.
The total contribution for the LJ regularization is then,
\begin{equation}
\label{eq:gate-loss}
\mathcal{L}_{\text{LJ}} = \lambda_v \mathcal{L}(v) + \lambda_\text{gate}  \frac{1}{N}\sum_{i=1}^N \mathcal{L}_{\rm gate}^{(a, \kappa)}(v_i).
\end{equation}

\paragraph*{Parameter corrections for solvation}
\label{sec:method.finetuning-solvation}
Thus far, we have not accounted for changes in molecular interactions on solvation. We capture these changes by training a \emph{solvation head} on top of the pretrained \emph{base model} (as obtained above), which learns a correction to the non-bonded parameters $\boldsymbol{\Phi}_\text{nb}$. 
The predicted charges in solution take the form $q_i^{\sol} = q_i + \Delta q_i$, where $q_i$ are the charge predictions in vacuum and $\Delta q_i$ is the correction learned by the solvation head, predicted through bond charge fluxes as in the base model. 
The corrections to the LJ parameters follow Eq.~\eqref{eq:LJ-correction}.
Unlike the base model, both $\sigma_i$ and $\epsilon_i$ can vary for all atoms, except for hydrogens whose $\sigma_i$ was left unchanged by the gate function in the base model.
The corrections are optimized by supervising the resulting energies against the QM interaction energy in solution. This energy is composed of the solute-solvent interaction $E_\text{solute-solvent}$, as well as the change in the nonbonded energy of the solute due to solvent-induced polarization ($E^\text{solute}_\text{nb}(q^{\sol}, \sigma', \epsilon') - E^\text{solute}_\text{nb}(q, \sigma, \epsilon)$), 
\begin{multline}
\begin{split}
    E_\text{int}^\text{MM} =  E_\text{solute-solvent}(q^{\sol}, \sigma', \epsilon') 
    + E^\text{solute}_\text{nb}(q^{\sol}, \sigma', \epsilon') \\- E^\text{solute}_\text{nb}(q, \sigma, \epsilon) 
    + \frac{1}{2} \sum_i J_{Z_i}\, (\Delta q_i)^2.
    \end{split}
\label{eq:eint-mm}
\end{multline}
The final term penalizes charge redistribution through the second-order charge-equilibration hardness $J_{Z_i}$~\cite{Rappe91} indexed by chemical species $Z_i$. Since $\Delta q_i$ depends only on the local environment of the solute, this contribution is constant across conformations. To account for the representation of solvation interactions through the TIP3P water model in downstream simulations, the solvation head is trained against QM interaction energies scaled by a factor of $s = 0.915$ (see SI Sec.~\ref{si:energy-scaling} for more details).

Yet again, optimizing against interaction energies does not uniquely determine how it must be partitioned between electrostatic and vdW contributions. In our experiments, we observed that without any additional supervision, most of the interaction energy could be accounted for by LJ corrections, meaning $\Delta q \approx 0$ (Sec.~\ref{sec:result-cond}). We therefore introduce additional constraints on the solute dipole and traceless quadrupole moments described in SI Sec.~\ref{si:model.solvation} to resolve this parameter degeneracy.

\begin{figure*}[htb]
    \centering
    \includegraphics[width=\linewidth]{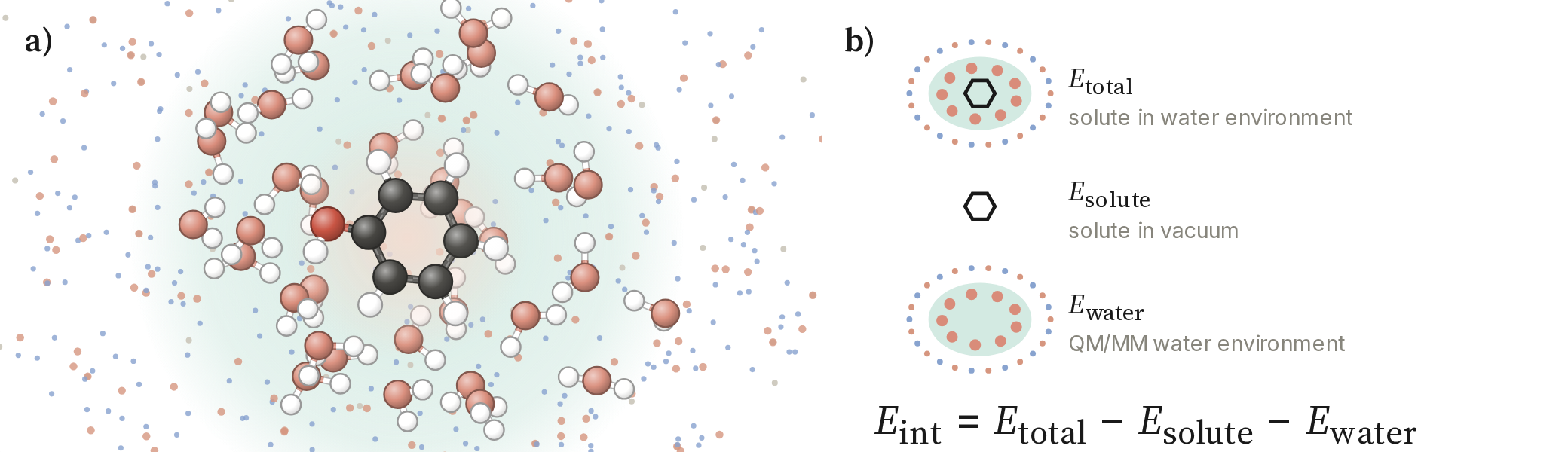}
    \caption{Schematic of the QM water-cluster data for training the solvation head. a) The solute molecule (phenol), along with the 35 nearest waters, is treated quantum mechanically. The remaining surrounding water molecules are represented using 2502 TIP3P point charges. b) The solute-solvent interaction energy $E_\text{int}$ is obtained from three calculations and used as training targets for the solvation head.}
    \label{fig:cluster}
\end{figure*}

\section{Results}
\subsection{Datasets}
To demonstrate our framework, we consider datasets spanning isolated molecules, molecular complexes, and molecules solvated in water, whose QM reference is computed using $\omega$B97M-V/def2-TZVPD (as in OMol25~\cite{levine2026openmolecules2025omol25}). 
For training the base (vacuum) model, we combine four subsets of OMol25, namely, SPICE2~\cite{eastman2022spicedatasetdruglikemolecules,SPICE24}, GEOM~\citep{axelrod2022geom}, OrbNet Denali~\citep{Christensen_2021}, and ANI-2x~\cite{Devereux2020}, with four additional peptide datasets comprising capped residues, charged termini, water-sampled peptide-bond geometries, and zwitterionic tripeptides.
We group conformers by molecular identity, remove fragmented geometries and extreme distortions, and split the data by molecule type for training, validation and testing~\footnote{For a fair comparison with \gBOND{} and espaloma~\citep{espaloma2022}, we use the same reported subset of SPICE for validation.} (SI Sec.~\ref{si:data}). 
The resulting dataset contains a total of 7.2 million conformations of 177,000 molecules and covers twelve elements [H, B, C, N, O, F, Si, P, S, Cl, Br, I]. Of these, the wavefunctions for approximately one million conformers are reported in OMol, from which we compute ESP labels with Multiwfn~\citep{multiwfn2012,multiwfn2024,mbis2016} and atomic volume ratios $v_i$ using MBIS density partitioning~\citep{mbis2016}.

For the solvation correction, we construct a dataset of 1,706 chemically diverse solute molecules in an explicit QM/MM water environment (as shown in Fig.~\ref{fig:cluster}). For each configuration, we compute the interaction energy, forces, and solvent-induced dipole and quadrupole shifts, using three single-point calculations (isolated solute, solute with nearest solvent water molecules treated with QM in an MM water box, and the QM/MM water solvent alone) in ORCA~\citep{ORCA,ORCA6}. 
While training the solvation head, we also include interaction energies from 1{,}635 DES370K dimers (223k conformations from OMol25, and hold out a validation split to evaluate the base model in Sec.~\ref{sec:result-gas}) and 10 solvated peptide clusters (240 conformations).
Dataset sizes and available labels are summarized in SI Sec.~\ref{si:data} along with details of data generation and curation.

\subsection{Charges and intermolecular interactions}
\label{sec:result-gas}
We first assess the quality of the learned charges by evaluating how well they reproduce the QM electric response properties.
\begin{table}[tb]
\caption{RMSE on the electrostatic potential (ESP) ($10^{-3}\,e$/\AA) and MAE on molecular dipole moments (D) relative to reference values computed at the $\omega$B97M-V level for the SPICE PubChem test molecules. Computational cost is reported as the average CPU time in seconds for charge assignment when charges are predicted separately, and as the total time for force-field parameterization when charges are predicted together with other FF parameters.
}
\label{tab:charges}
\small\setlength{\tabcolsep}{4pt}
\begin{ruledtabular}
\begin{tabular}{lccc}
Model & ESP & Dipole & Wall Time [$s$]\\
\hline
\gFF{}& 6.75 & 0.74 & 0.03$^{*}$\\
MBIS& 7.15 & 0.69 & $\sim\!10^4$\\
AM1-BCC& 10.4 & 1.25 & 49\\
Sage 2.3.0& 10.4 & 1.33 & 1.4$^{*}$\\
espaloma-charge 0.3.2 & 12.5 & 1.85 & 0.22\\
Garnet & 18.8 & 3.84 & 0.02$^{*}$\\
ByteFF-Pol (perm.\ + induced)& 11.4 & 1.58 & 0.09$^{*}$\\
ByteFF-Pol (permanent only)& 13.3 & 1.87 & 0.09$^{*}$\\
\end{tabular}
\end{ruledtabular}
\begin{flushleft}
    \footnotesize $^{*}$Time to parameterize the full force field
\end{flushleft}
\end{table}
Table~\ref{tab:charges} compares the accuracy of the ESP and molecular dipole moments predicted by \gFF{} on the SPICE PubChem test set with other published charge models (values recomputed in this work). \gFF{} yields an ESP error of $6.75\times10^{-3}$ e/\AA{} and a dipole error of 0.74 D, comparable to the MBIS partition of the same QM density, both of which outperform traditional empirical charge schemes such as AM1-BCC and stand-alone machine-learned charge models such as espaloma-charge~\cite{Wang_2024} and Garnet~\cite{blanco2026training}. \gFF{} also reduces the computational burden (wall time) of parameterizing force field parameters compared to these classical charge models by orders of magnitude. We find that despite closely reproducing its target MBIS charges well, Garnet does not achieve the same accuracy on the electronic properties or on the ESP as these quantities can nonlinearly amplify the error in charge predictions. The same trend is observed when the loss function in Eq.~\eqref{eq:loss} is modified to directly target charges (SI Sec.~\ref{si:ablation}). 

Next, we turn to molecular dimers, where the nonbonded parameters influence the accuracy of the intermolecular interactions.
Tab.~\ref{tab:des370k_dimer_errors} reports errors on 327 held-out DES370K dimers.
\gFF{} exhibits a lower energy error than other nonpolarizable force fields and an energy error comparable to that of the polarizable ByteFF-Pol model. Among the reported models, Garnet has the lowest energy error but the highest force error, whereas \gFF{} predicts forces substantially more accurately than all other models.
\begin{table}[htb]
\caption{RMSE on dimer energies and atomic forces on 327 held-out DES370K dimers (34{,}120 conformers) from \gFF{} compared against GAFF~\citep{gaff2004}, Sage~\citep{openff_sage}, Garnet~\citep{blanco2026training}, ByteFF-Pol~\citep{Zheng_2026}.}
\label{tab:des370k_dimer_errors}
\begin{ruledtabular}
\begin{tabular}{lcc}
Model & Dimer energy& Force\\
 & (kcal/mol) & (kcal/mol/\AA) \\
\hline
GAFF        & 2.71  & 8.25 \\
Sage& 3.84  & 11.3\\
Garnet$^{*}$& 1.27 & 11.5\\
ByteFF-Pol        & 1.44  & 7.97 \\
\gFF{} & 1.55 & 4.32 \\
\end{tabular}
\end{ruledtabular}
\begin{flushleft}
    \footnotesize $^{*}$Some of the DES370K conformers used for this validation may have been included in Garnet training.
\end{flushleft}
\end{table}

Finally, we examine the influence of the physics-informed regularization on the accuracy of our model by varying the contribution of the ESP and LJ term in Eq.~\eqref{eq:loss}. Omitting the ESP and volume-ratio terms from the model loss ($\lambda_{\text{ESP}}=\lambda_{v}=0$) does not change the accuracies of energies and forces in vacuum but degrades the resulting ESP and dipole predictions and also worsens the transferability of the model beyond the training set. More details are provided in SI Sec.~\ref{si:ablation}.

\begin{table*}[ht]
\caption{Comparison of the mean absolute error (MAE) and mean signed deviation (MSD) in kcal/mol and the Pearson correlation ($R$) on FreeSolv hydration free energies from \gFF{}, espaloma~\cite{espaloma2022}, Garnet~\cite{blanco2026training}, ByteFF-Pol~\cite{Zheng_2026}, Sage~\cite{openff_sage} and GAFF~\cite{gaff2004}. For \gFF, we report errors from both the base model trained only on vacuum data and the model with the solvation correction (corrected).
}
\label{tab:cond}
\small\setlength{\tabcolsep}{3pt}
\begin{ruledtabular}
\begin{tabular}{lccccccc}
 & \multicolumn{2}{c}{\gFF} & & & & & \\
\cline{2-3}
 Metric & corrected & base&espaloma & Garnet & ByteFF-Pol$^*$& Sage & GAFF \\
\hline
MAE & 0.97 &  2.63&1.07& 3.41& 1.19& 1.08& 1.08\\
MSD& 0.01&  2.60&0.34& $-$3.32& 0.14& 0.01& 0.37\\
 Pearson $R$& 0.94& 0.90& 0.95& 0.85& 0.89& 0.94&0.94\\
\end{tabular}
\end{ruledtabular}
\begin{flushleft}
    $^*$On a representative subset of 83 molecules, as ByteFF-Pol's functional form is $\sim35\times$ more expensive to simulate than a classical force field. \gFF{} has an MAE of 0.76\,kcal/mol on the same subset.
\end{flushleft}
\end{table*}

\subsection{Training on solvated environments}
\label{sec:result-cond}
The base \gFF{} model presented so far has been trained on isolated molecules and cannot describe the interactions of molecules with their solvation environment. This is well exemplified by our dataset of solute-water clusters, on which we evaluate both the base model and the solvation head (as described in Sec.~\ref{sec:method.finetuning-solvation}). The corrections to the atomic charges and LJ parameters are learned on top of a frozen base model from the solute-water cluster data. 
With these corrections, the mean error of the solute-water interaction energy falls from 13.8~kcal/mol per solute with the base model to 9.5~kcal/mol on 340 held-out clusters. 
As anticipated in Sec.~\ref{sec:method.finetuning-solvation}, the additional dipole and quadrupole supervision helps break the parameter degeneracy while training the solvation head. Without these constraints, the model converges to similar errors on the interaction energy during training, but most of this fit is predominantly absorbed by the LJ corrections and fails to transfer to the test set (SI Sec.~\ref{si:ablation}).

A more realistic and crucial test, however, is whether the model transfers well across a simulation and is able to reproduce statistical observables. We take the example of hydration free energies, which quantify the favorability of transferring a solute from vacuum into water~\citep{Mobley2014freesolv}, and are computed as,
\begin{equation}
    \Delta G_\text{hyd} = \Delta G_\text{vac} - \Delta G_\text{solvated}.
    \label{eq:hydration-free-energy}
\end{equation}
$\Delta G_\text{vac}$ and $\Delta G_\text{solvated}$ denote the changes in free energy associated with decoupling the nonbonded interactions of the solute in vacuum and in water, respectively, obtained via alchemical molecular dynamics simulations~\cite{Matos2017freesolv}.

In Tab.~\ref{tab:cond}, we report the mean absolute error (MAE, which is also referred to as mean unsigned error, MUE, in literature) and the mean signed deviation (MSD) of the hydration free energies, which we computed for a variety of force fields\footnote{GAFF values are taken from the FreeSolv database~\citep{Matos2017freesolv}, which matches our simulation protocol.}, against the experimental FreeSolv reference. Across all 642 molecules in FreeSolv, \gFF{} achieves an MAE of 0.97~kcal/mol with negligible systematic bias (MSD $0.01$), and the lowest MAE among all force fields being compared.
The base model already captures the relative variation in hydration free energies across this validation set, but systematically underestimates their magnitude, as evidenced by the high Pearson correlation and high MSD.

\begin{figure*}[ht]
    \centering
    \includegraphics[width=\linewidth]{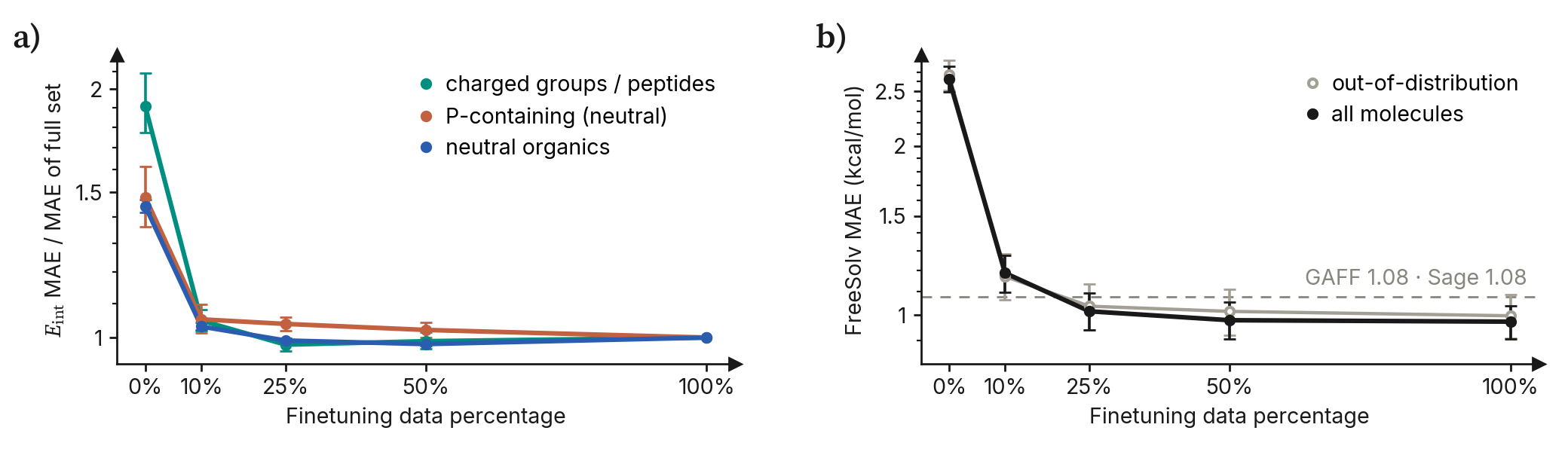}
    \caption{
    Model performance as a function of training the solvation heads on nested subsets comprising 10, 25, 50, and 100\,\% of the total 1{,}033 training QM water solutes, while the parameters of the base model are held fixed.
    a)~MAE of the solute-water interaction energy relative to the model trained on the full dataset (100~\%), evaluated on 340 held-out clusters spanning different chemistries, for charged groups and peptides (green), P-containing molecules (red) and neutral organic molecules (blue). 
    b)~MAE (kcal/mol) of the hydration free energies for the 642 FreeSolv molecules (black), including the 384 molecules that are outside the training distribution (gray). For comparison, the errors from GAFF and Sage (both equal to 1.08~kcal/mol) on the FreeSolv benchmark are indicated by a dashed line. Error bars in both panels indicate 95\,\% confidence intervals.
    }
    \label{fig:data-eff}
\end{figure*}

\subsection{Model transferability across chemical environments and size}
\begin{table}[htb]
  \centering
  \caption{Mean absolute error (kcal/mol) on the hydration free energy for 258 molecules seen during training (in-distribution) and 384 molecules absent from training for both the base model and solvation head (out-of-distribution) against the FreeSolv reference.  }
  \label{tab:freesolv-split}
  \begin{ruledtabular}
  \begin{tabular}{lcc}
    & in-distribution  & out-of-distribution  \\
    \hline
    \gFF   & 0.94& 1.00\\
    GAFF   & 1.06& 1.09 \\
    Sage   & 1.09& 1.07\\
  \end{tabular}
  \end{ruledtabular}
\end{table}

As a stringent test of transferability across chemical space, we evaluate the reliability of \gFF{} in predicting the FF parameters for molecules beyond the training set. Of the 642 FreeSolv molecules, 384 molecules are neither in the data used to train the base model nor in the solute-water cluster data used to train the solvation corrections, and have a median Tanimoto similarity of only 0.38 to the nearest cluster solute. Despite this chemical dissimilarity, \gFF{} achieves comparable hydration free energy accuracy on these out-of-distribution molecules as on those included in the training set and has the lowest error across both groups (Tab.~\ref{tab:freesolv-split}).

This transferability is already achieved without extensive solvation training data. For instance, the solvation head reported above was already trained on a fraction of the data used to train the base model. To further test the data requirements for training the solvation head, we retrain it on nested subsets containing 10, 25, 50, and 100\,\% of the available solute-solvent clusters (Fig.~\ref{fig:data-eff}). With just 25\,\% of the data, the model already exceeds the accuracy of GAFF on FreeSolv, and almost settles at its final accuracy with 50\,\% of the data. This data efficiency possibly reflects both the broad chemical coverage of the base model, which is exposed to diverse chemistry during its training, and the physical priors built into our architecture.

The charge initialization introduced in Sec.~\ref{sec:method.charge} allows \gFF{} to easily scale to molecules far larger than those in its training data while maintaining efficiency at inference. For instance, ubiquitin ($\sim$1{,}200 atoms) can be parameterized in approximately one second on a single CPU core (compared to roughly 40 minutes with AM1-BCC). The parameterization time of \gFF{} scales almost linearly with size, enabling molecules comprising over 100{,}000 atoms to be resolved in a few seconds on a single GPU, which is a substantial speed-up over other MLFFs. As \gFF{} retains the classical MM functional form, it also inherits its efficiency and enables simulations of thousands of nanoseconds per day for large biomolecular systems with tens of thousands of atoms.

\begin{figure}[htb]
    \centering
    \includegraphics[width=\linewidth]{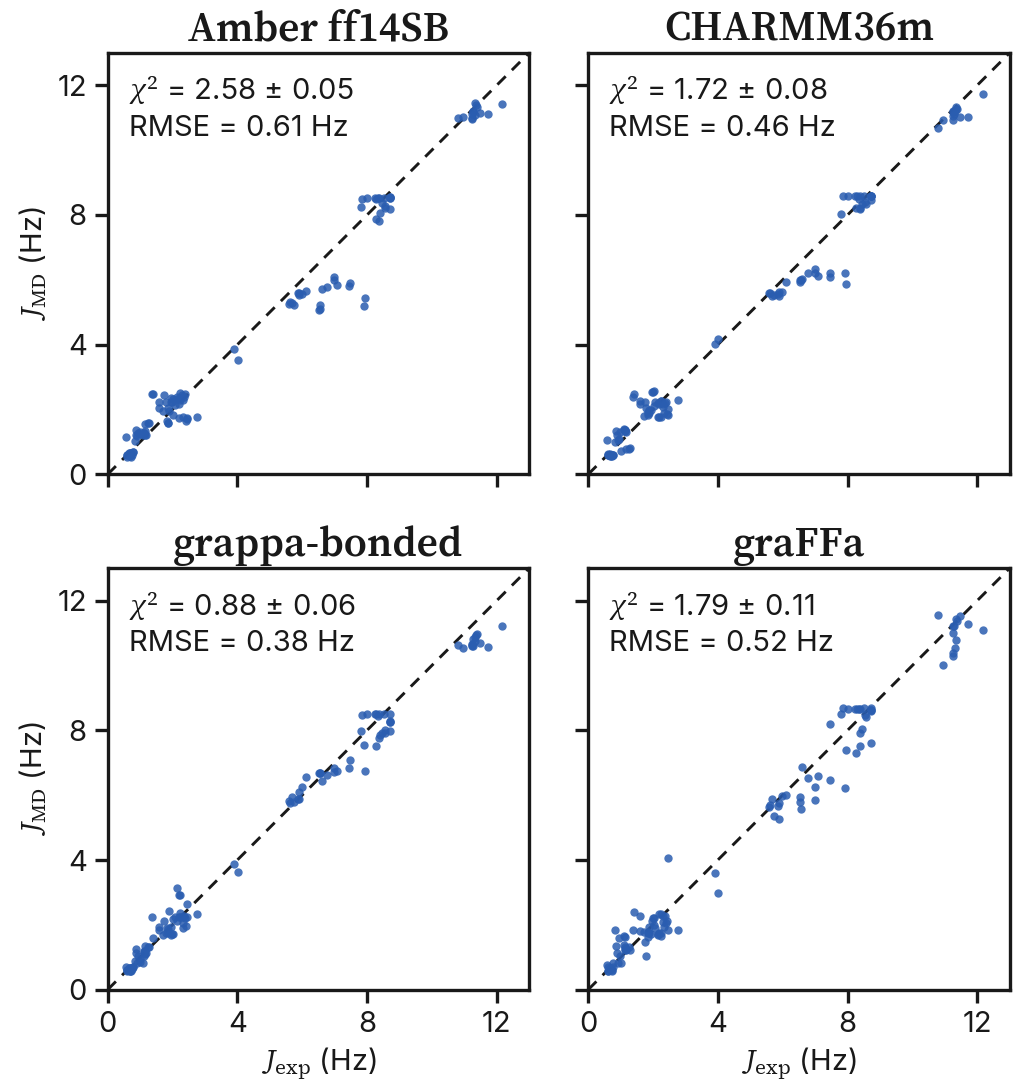}
    \caption{Backbone NMR $J$-couplings from MD simulations from experiment~\citep{Graf2007,Hagarman2010} for 13 short peptides (121 couplings) compared with simulation using Amber ff14SB, CHARMM36m, \gBOND{} and \gFF{}.
    Couplings are averaged over three independent 100~ns simulations in explicit TIP3P water. We report the RMSE and the reduced Pearson $\chi^2$ as insets.}
    \label{fig:j-couplings}
\end{figure}

To assess the accuracy of simulations (and thus the transferability of the learned parameters), we evaluate the conformational sampling from the resulting force field in explicit-solvent MD simulations by comparing NMR $J$-couplings calculated from backbone dihedral angles as explained in Ref.~\citenum{grappa2025}. 
For a set of 13 small peptides, taken from Ref.~\citenum{grappa2025}, with published experimental data~\citep{Graf2007, Hagarman2010}, \gFF{} is comparable in accuracy to the dedicated protein force field CHARMM36m~\citep{huang2017charmm36m} and more accurate than Amber ff14SB~\citep{Maier2015} (Fig.~\ref{fig:j-couplings}).
\gBOND, which only predicts the bonded terms and combines them with nonbonded parameters from Amber, explicitly refined to reproduce experimental data, performs better than all other approaches.
Thus, even without fine-tuning on experimental data or protein-specific torsions, our model approaches the accuracy of established and performant force fields.

\section{Conclusions}
In this work, we address the problem of learning a complete MM force field directly from ab initio QM energies and forces. Learning parameters that translate into physically consistent and transferable force fields requires sufficiently constraining how the total energy is decomposed among the different interaction terms in the MM functional. We show that a model design and training strategy informed by physical inductive biases can provide an effective way to address these challenges. To this end, we introduce \gFF{}, which predicts both bonded and nonbonded parameters simultaneously, while supervising the predicted atomic charges through the electrostatic potential and the LJ parameters through TS-vdW volume ratios. Even though these nonbonded parameters are not optimized against any reference values, their implicitly recovered values are meaningful. For example, thanks to the supervision on ESP, the predicted charges provide computationally inexpensive alternatives to electrostatic parameters obtained from electron density partitioning and yield accurate electronic response properties, including molecular dipoles. 

We present a training strategy that benefits from increasingly available large and diverse molecular QM datasets to pretrain a base FF model. Solvation effects can then be separately incorporated by optimizing a few additional physically motivated parameters. Using the example of a water solvent, we demonstrate that the solvation corrections can be trained with comparatively little data. The resulting model enables stable simulations and reproduces statistical properties. For example, we recover accurate predictions of the hydration free energies for the FreeSolv dataset.  The modularity of our training strategy allows the same base model (which will be made publicly available) to be adapted to other solvation environments at a reduced overhead. 

Finally, the combination of physical inductive biases in the model and broad data coverage makes the model transferable across chemical and configurational spaces, and allows the parameterization of proteins, which contain orders of magnitude more atoms than the small molecules used for training. \gFF{} reduces the cost of protein parameterization by manyfold and reproduces backbone NMR $J$-couplings of short peptides, despite being trained entirely on QM energies and forces of much smaller molecules. These results indicate that our framework is a promising step towards bridging the cost-accuracy tradeoff in molecular modeling, i.e., approaching the accuracy of QM methods at the cost of classical force fields.

\begin{acknowledgments}
This project has received funding from the European Research Council (ERC) under the European Union’s Horizon 2020 research and innovation programme (grant agreement No.~101002812).
Computations were performed on the HPC system Otter at the Max Planck Computing and Data Facility.
The Flatiron Institute is a division of the Simons Foundation.

\noindent
\textbf{Conflict of interest statement}
The authors have no competing interests to declare. A previous version of this manuscript was accepted at the ~\href{https://openreview.net/forum?id=iw2CBm8FoW&referrer=%5Bthe%20profile%20of%20Berkay%20G%C3%BCnes%5D(%2Fprofile%3Fid%3D~Berkay_G%C3%BCnes1)}{NeurIPS Workshop ML4Molecules, 2026}~\cite{günes2026learningconsistentmolecularmechanics}.
\\
\textbf{AI disclaimer}
We used Claude as an assistant to write and debug analysis, plotting, and workflow scripts and to create figures. All code was reviewed and tested by the authors, and the authors take full responsibility for the content of this article. We also used LLMs to edit and proofread text.\\
\textbf{Author contributions}
BG developed the code and methodology, performed simulations, and obtained numerical results. BG and LS conceptualized the framework for incorporating physical constraints.
JN and BG wrote the first draft of the manuscript. FG and JN supervised the project. 
All authors discussed the results and reviewed the final version of the manuscript.
\end{acknowledgments}

\section*{Supplementary Information}
Additional experiments and tabulated results are reported in the accompanying supplementary information. 

\section*{Data and code availability} All the code used in this study will be made publicly available upon acceptance. The data curated as part of this work will also be released.

\bibliography{refs}
\onecolumngrid\clearpage
\newpage
\section*{Supplementary Information}
\renewcommand{\thefigure}{S\arabic{figure}}
\renewcommand{\theequation}{S\arabic{equation}}
\setcounter{section}{0}
\let\paragraph\originalparagraph
\raggedbottom

\section{Model Architecture}
\label{si:model}

\subsection{Charge groups and initialization}
\label{si:model.charge_groups}
As mentioned in Sec.~\ref{sec:method.charge}, atomic charges $q_i^{(0)}$  are initialized from a partition of the molecule into charge groups $g$. The charge $Q_g$ of each charge group can be written as a sum over atomic charges $q_i$, $\sum_{i \in g} q_i = Q_g$. In the following, we describe how charge groups are defined, sampled during training, and used to obtain the atomic charges.

\paragraph*{Charge units and groups:}
Following \gBOND~\cite{grappa2025}, the model receives the molecular geometry as input, and the atomic numbers, the number of neighbors of the respective node (degree) and membership in loops of length 3 to 8 (ring membership) as additional node features. Since bond orders are not explicitly used as inputs, molecules with different bond orders (i.e., resonance structures) would map onto the same node embedding, even though they correspond to different partial charges per atom. Therefore, instead of assigning atomic charges directly, we group atoms into units over which the total formal charge would be invariant to the bond-order assignment. 

A unit can comprise (i) hydrogens bonded to a heavy atom, (ii) each ring of at most 8 atoms, (iii) atoms whose formal charge assignments differ across resonance structures, along with the atoms involved in the corresponding charge redistribution, and (iv) any charged terminal heavy atom together with its central atom and all terminal heavy neighbors of that center.
A unit with nonzero total charge is referred to as a ``charge group''. Charge groups are connected via cuttable bonds, defined as acyclic bonds between heavy atoms, and are not contained within a unit.

\paragraph*{Sampling charge groups for training:}
The charge units defined above remain intact, but can be combined into charge groups in several different ways. To avoid fitting to a particular unit combination, we resample charge groups at every training step in three ways
\begin{itemize}
    \item Uniform (quarter of training steps): the entire molecule is treated as a single group with $Q_g = Q_{\text{tot}}$.
    \item Units (quarter of training steps): each charged unit is treated as a distinct group, and all uncharged atoms form a single neutral group.
    \item Random fragments (half of the training steps): each cuttable bond is independently cut with uniform probability $p \sim \mathcal{U}(0.1, 0.9)$.
\end{itemize}
At inference, molecules are partitioned into charge units from their SMILES representation (or by residue for proteins from PDB/OpenMM topologies) by default.

\paragraph*{Atomic charge initialization:} Within each charge group, we distribute $Q_g$ to each constituent atom using atomic embeddings $\mathbf{h}_i$. A per-atom MLP predicts two scores $s_i^+, s_i^- = \text{MLP}_{\text{atom}}(\mathbf{h}_i)$ corresponding to a positive and negative charge assigned to the atom, respectively. Depending on the sign of the group charge $Q_g$, the score with the corresponding sign is converted to an atomic charge by multiplying the normalized score (via softmax over the group) by the total charge as
\begin{align}
q_i= Q_g \, p_i^{\text{sign}(Q_g)}, \quad i \in g,
\end{align}
where $p_i^{\text{sign}(Q_g)} =  \frac{\exp\left(s_i^{\text{sign}(Q_g)}\right)}{\sum_{k \in g} \exp\left(s_k^{\text{sign}(Q_g)}\right)}$ and we use $s_i^+$ when $Q_g>0$ and $s_i^-$ when $Q_g<0$. This allows the model to learn separate charge assignments for the atom when it is part of different charge groups. This formulation does not affect neutral groups, but their atomic charges can nevertheless be predicted to be nonzero through an additional net-zero term that allows for charges to redistribute within the group,
\begin{align}
q_i^{(0)} = q_i + a_g \left(p_i^+ - p_i^-\right), 
\end{align}
where $a_g = \sum_{k \in g} \text{MLP}_{\text{distribute}}(\mathbf{h}_k)$ controls the magnitude of the charge redistribution within the group. Since both $p_i^\pm$ are normalized over the group, $\sum_{i \in g} (p_i^+ - p_i^-) = 0$ and the additional term preserves $Q_g$. The last layers of $\text{MLP}_{\text{atom}}$ and $\text{MLP}_{\text{distribute}}$ are initialized to zero so that the initial charge assignment corresponds to a uniform distribution of the group charge on the $N_g$ atoms in the group ($q_i = Q_g/N_g$).

\subsection{Bond charge flux prediction}\label{si:model.charge_flux}
The bond-charge fluxes (Eqs.~\eqref{eq:bci},\eqref{eq:charge-w}, and \eqref{eq:charge-flux}) are predicted using an initial flux MLP and $T = 2$ refinement layers. Each flux MLP consists of three hidden layers of width $[256, 128, 64]$ with SiLU activations. 
In each refinement layer (Eq.~\ref{eq:charge-flux}), the gating network $\text{MLP}_{\text{gate}}^{(t)}$ is a two-layer MLP acting on permutation-symmetric features $\mathbf{h}_i + \mathbf{h}_j$ and $\mathbf{h}_i \odot \mathbf{h}_j$, followed by a sigmoid activation $\xi$.
The last layer of each refinement MLP is initialized to zero, meaning they act as an identity at the first step.
Since each flux acts locally across bonded pairs, the information of initial charge propagates at most $T + 1 = 3$ bonds through message passing.

\subsection{Solvation correction head}\label{si:model.solvation}
The solvation correction head takes the frozen graph atom embeddings $\mathbf{h}_i$ from the base model (trained on data without any solvation, or in vacuum) as input (input size 64, hidden layer size 16, dropout 0.1) and predicts charge corrections $\Delta q_i$ through bond flux corrections $\Delta w_{ij}$ and LJ parameter offsets $(\Delta \ln \sigma_i, \Delta \ln \epsilon_i)$. The corrections are trained using the solute-water clusters and the DES370K dimers, keeping the weights of the base model frozen and optimizing the following loss function, 
\begin{align}
\mathcal{L}_\text{solvation} = \lambda_\text{int}\,\mathcal{L}_\text{int} + \lambda_\mu\,\mathcal{L}_\mu + \lambda_\Theta \,\mathcal{L}_\Theta + \Gamma(\Delta q, \Delta \ln \sigma, \Delta \ln \epsilon ),
\label{eq:loss-solv}
\end{align}
where $\mathcal{L}_\text{int}$ is the MSE of the \emph{scaled} interaction energies in Eq.~\ref{eq:eint-mm} (see Sec.~\ref{si:energy-scaling}) and $\lambda_\text{int}$ controls its weight in the overall loss (see Tab.~\ref{tab:hyperparams-solv}). 
As fitting the interaction energies does not uniquely constrain the decomposition between the electrostatic and vdW terms, we additionally regularize the predicted charge corrections $\Delta q_i$ against the solvent-induced shifts in solute dipole ($\Delta \boldsymbol{\mu}$) and traceless quadrupole moments ($\Delta \boldsymbol{\Theta}$) as, 
\begin{align}
\mathcal{L}_\mu &= \left\| \sum_i \Delta q_i \mathbf{r}_i - \gamma \,\Delta \boldsymbol{\mu} \right\|^2, \\
\mathcal{L}_\Theta &= \left\| \sum_i \Delta q_i \left(\mathbf{r}_i \mathbf{r}_i^\top - \frac{1}{3} r_i^2 \mathbf{I}\right) - \gamma \,\Delta \boldsymbol{\Theta} \right\|^2,
\end{align}
where the sums are over the atoms in the solute molecule, $\mathbf{r}_{i}$ denotes atomic displacement relative to the solute center of mass, and $\Delta\boldsymbol{\mu}$ and $\Delta\boldsymbol{\Theta}$ are the differences between the dipole and quadrupole moments of the solute in the water cluster and in vacuum as computed using MBIS and evaluated on the same geometry. 

Fixed charge models can represent polarization effects only on average, and the effective charges best suited for condensed-phase simulations lie between those of the isolated and fully polarized molecule~\citep{Cerutti2013,Schauperl2019}. Consequently, we train $\Delta q_i$ to reproduce a fraction $\gamma = 0.6$ of the shifts with respect to MBIS, in line with the 60~\% aqueous-phase contribution recommended for RESP2 charges~\citep{Schauperl2019}.
The last term in Eq.~\eqref{eq:loss-solv} is a regularization on the magnitudes of corrections for the $N$ solute atoms,
\begin{align}
\Gamma(\Delta q, \Delta \ln \sigma, \Delta \ln \epsilon ) = \frac{1}{N}\sum_{i}\left[(\Delta q_i)^2 + (\Delta\ln\sigma_i)^2 + (\Delta\ln\epsilon_i)^2\right].
\end{align}

For the DES370K dimers, we use the solvation head to further finetune the LJ parameters by setting $\Delta q_i = 0$ so the optimization loss only consists of $\mathcal{L}_\text{int}$ and $\Gamma$.

\subsection{Interaction Energy Scaling}\label{si:energy-scaling}
As mentioned in the main text, when training the solvation correction head, we target scaled QM interaction energies, $E_\text{int}^\text{train} = s\, E_\text{int}^\text{QM}$. The scaling factor $s$ accounts for the difference between the reference interaction energies and those described by a fixed charge water model used in subsequent simulations, and is determined by comparing the energies obtained when treating water molecules quantum mechanically and those obtained when using a TIP3P water model.
We construct water clusters following the same protocol as for the solute-water clusters in Sec.~\ref{sec:method.finetuning-solvation} and Fig.~\ref{fig:cluster}, replacing the central solute with a water molecule and compute its QM interaction energy with the surrounding water molecules using the same electronic-structure and embedding protocol. We then evaluate the interaction energy for the same configurations using TIP3P for the central and surrounding water molecules. Computing ratio of the mean MM and QM energies over fifteen independent snapshots,
\begin{equation}
    s = \frac{\langle E_{\text{int}}^{\text{MM}} \rangle}{\langle E_{\text{int}}^{\text{QM}} \rangle},
\end{equation}
we obtain the scaling factor $s = 0.915 \pm 0.022$. 
We note that the same calibration can be performed for any other fixed charge model using the same scheme. 

\subsection{Hyperparameters and training details}\label{si:model.hyperparameter}
\begin{table}[h]
\caption{Hyperparameters used for training the base \gFF{} model.}
\renewcommand{\arraystretch}{0.8}
\label{tab:hyperparams-base}
\begin{ruledtabular}
\begin{tabular}{lc}
Hyperparameter & Value \\
\hline
\multicolumn{2}{c}{\emph{Graph neural network}} \\
\hline
Layers & 4 \\
Hidden dimensions & 512 \\
Attention heads & 16 \\
Embedding dimension & 256 \\
Dropout & 0.3 \\
\hline
\multicolumn{2}{c}{\emph{Symmetric transformer}} \\
\hline
Transformer layers & 1 \\
Transformer hidden dim & 512 \\
Attention heads & 8 \\
Pooling layers & 4\\
Pooling hidden dim & 256 \\
Dropout & 0.5 \\
\hline
\multicolumn{2}{c}{\emph{Nonbonded Heads}} \\
\hline
MLP hidden dim & [256, 128, 64] \\
Bond flux refinements& 2 \\
$a^2$& 0.25\\
$\kappa$& 0.03 \\
\hline
\multicolumn{2}{c}{\emph{Training setup}} \\
\hline
Optimizer & Schedule-Free AdamW \\
Learning rate & $10^{-4}$ \\
Batch size & 128 \\
Conformers per molecule per step & 32 \\
Max epochs & 3000 \\
Early stopping patience  & 50 epochs\\
Early stopping relative tolerance & $5\times10^{-4}$ \\
\hline
\multicolumn{2}{c}{\emph{Loss Contributions in Eq.~\eqref{eq:loss}}} \\
\hline
$\lambda_E$ & 2.0 \\
$\lambda_F$ & 1.0 \\
$\lambda_\text{ESP}$ & 1000 \\
$\lambda_v$ & 1000 \\
$\lambda_{\rm gate}$ & 100 \\
Huber loss threshold (force / energy) & 100 / 20 \\
\end{tabular}
\end{ruledtabular}
\end{table}

The base \gFF{} architecture (Tab.~\ref{tab:hyperparams-base}) builds on \gBOND~\cite{grappa2025}, using a 4-layer graph-attention network followed by a 1-layer symmetric transformer and 3 pooling layers to predict bonded parameters $\boldsymbol{\Phi}_{\mathrm{b}}$.
All hyperparameters used for training the base model and solvation head are listed in Tables~\ref{tab:hyperparams-base} and~\ref{tab:hyperparams-solv}, respectively.

The base \gFF{} model was optimized using Schedule-Free AdamW~\citep{defazio2024roadscheduled} with a Huber loss on energies (threshold= 20 kcal/mol) and forces (threshold 100 kcal/mol/\AA{}). 
We use early stopping to terminate training when validation loss does not improve by a relative tolerance of $5 \times 10^{-4}$ over 100 consecutive epochs.

\begin{table}
\centering\small
\caption{Architecture and training hyperparameters of the solvation correction head.}
\label{tab:hyperparams-solv}
\renewcommand{\arraystretch}{0.8}
\begin{ruledtabular}
\begin{tabular}{lc}
Hyperparameter & Value \\
\hline
\multicolumn{2}{c}{\emph{Architecture}} \\
\hline
Input & GNN atom embeddings \\
Input dimension & 64 \\
Hidden dimension & 16 \\
Dropout & 0.1 \\
\hline
\multicolumn{2}{c}{\emph{Training setup and contributions in Eq.~\eqref{eq:loss-solv}}} \\
\hline
Batch size & 32 \\
$\lambda_\text{int}$ & 1.0 \\
Interaction energy scale ($s$) & 0.915\\
$\lambda_\mu$ & 3000\\
$\lambda_\Theta$ & 90\\
$\gamma$ & 0.6 \\
\end{tabular}
\end{ruledtabular}
\end{table}

\section{Additional ablations}
\label{si:ablation}
\subsection{ESP and LJ regularization in base model}
\begin{table}[hb]
\caption{RMSE on energy $E$ (kcal/mol), component-wise atomic forces $F$ (kcal/mol/\AA{}) and ESP ($10^{-3}~e$/\AA{}) on the SPICE2 PubChem test set,  median $\sigma$ (\AA{}) of carbonyl O and hydroxyl H on the Espaloma test set as the contributions of the charge and LJ parameter regularization are varied in Eq.~\eqref{eq:loss}. We also report the MAE (kcal/mol) on energies per dimer of the DES370K dataset for comparison.}
\label{tab:ablation-1}
\begin{ruledtabular}
\begin{tabular}{llccccc}
Hyperparameters & $E$ & $F$ & ESP & $\sigma_\text{O=C}$ / $\sigma_\text{H-O}$ & DES  \\
\hline
This work (Tab.~\ref{tab:hyperparams-base}) & 2.19 & 5.94 & 6.58 & 3.07 / 0.99 & 1.89\\
$\lambda_\text{ESP} =\lambda_v = 0 $ & 2.12 & 5.78 & 12.3 & 2.82 / 1.71 & 2.04  \\
$\lambda_\text{ESP} \neq 0, \lambda_v = 0$ & 2.15 & 5.85 & 6.72 & 2.68 / 1.37 & 2.06\\
$\lambda_\text{ESP} \neq 0,\lambda_v = 0, \lambda_\sigma = \lambda_\epsilon = 750$  & 2.22 & 6.14 & 6.96 & 2.98 / 1.79 & 1.84  \\
$\lambda_v \neq 0,\lambda_\text{ESP} =0, \lambda_q = 1000 $& 2.20 & 5.90 & 9.90 & 3.07 / 1.09 & 1.80  \\
$\lambda_v \neq 0,\lambda_\text{ESP} =1000, \lambda_q = 1000 $ & 2.22 & 5.89 & 6.91 & 3.07 / 1.05 & 1.90 \\
\end{tabular}
\end{ruledtabular}
\end{table}

In the main text, we motivated regularizing the predicted charges through the ESP rather than supervising them directly against reference charges, and similarly regularizing the LJ parameters through volume ratios. In this section, we compare this strategy against the alternative approach of directly supervising the predicted charges and LJ parameters. For this comparison, we only consider SPICE2 for training and validation.
To supervise the charges directly, we add the following to Eq.~\eqref{eq:loss} with weight $\lambda_q$
\begin{align}
\label{eq:charge-loss}
\mathcal{L}_{q} = \frac{1}{N_\text{atoms}}\sum_i \left(\tilde{q}_i-q_i^\text{MBIS}\right)^2,
\end{align}
where $q_i^\text{MBIS}$ denotes the reference MBIS charge. Similarly, $\mathcal{L}_{\sigma}$, $\mathcal{L}_{\epsilon}$ denote the MSE on the LJ parameters $\sigma$ and $\epsilon$, respectively and added to the training loss with weights $\lambda_\sigma$ and $\lambda_\epsilon$. Tab.~\ref{tab:ablation-1} summarizes the errors obtained on SPICE2 from representative combinations of the hyperparameter sweep across $\lambda_\text{ESP},\lambda_v$ and $\lambda_q, \lambda_\sigma, \lambda_\epsilon$ (the latter are all zero by default),

Setting both the ESP and the effective-volume contributions to the loss to zero ($\lambda_{\text{ESP}} = \lambda_{v} = 0$) lowers the energy and force errors in SPICE2, but nearly doubles the ESP RMSE and increases the hydroxyl parameters $\sigma$. On the other hand, removing only the volume-ratio regularization (at fixed ESP regularization) recovers the accuracy of the ESP but allows both carbonyl O and hydroxyl H radii to drift, and increases the error of the DES dimer interactions. Replacing volume-ratio regularization with direct supervision of $\sigma$ and $\epsilon$ yields similar $\sigma$ parameters but increases the force errors. 
In terms of the electrostatic parameters (at fixed LJ regularization), directly supervising the MBIS charges worsens the ESP errors without significantly affecting energy or force errors. When direct charge supervision is combined with ESP loss during training, we recover the performance of the parameters adopted in this work (meaning additional regularization on charge does not change the loss much). 
We also find that directly initializing atomic charges (i.e., not using charge groups) also degrades the RMSE of the ESP to 8.15 $\times 10^{-3}\,e$/\AA{} without affecting the energy and force accuracies.

\subsection{Solvation head training }
Next, we consider the effect of the contribution of various terms in Eq.~\eqref{eq:loss-solv} used to train the solvation head. On the QM water clusters held out for validation, without any additional corrections to the charges and LJ parameters (i.e., training only on energies), the MAE on interaction energies is 13.09 kcal/mol. Including both charge shifts and LJ corrections almost halves this error to 7.94 kcal/mol but including only charge corrections ($\Delta q \neq 0$) or just the correction on LJ parameters incur a higher error, as seen in Tab.~\ref{tab:ablation-2}.  When the multipole regularization on $\Delta q$ is removed, the MAE $E_{\mathrm{int}}$ increases. 

Finally, we considered the effect of training the base model and solvation head together (as opposed to the current strategy of first training the base model and holding it fixed while the solvation head is trained) and observed no significant change in the energy/force errors of vacuum data ( 2.22 kcal/mol on energy, 5.95 kcal/mol/\AA{} on forces) but found the solvation interaction energy to be worse (MAE of 8.3 kcal/mol).

\begin{table}
\caption{Interaction energy MAE (kcal/mol) on the 328 held-out solute-water clusters as the contributions in Eq.~\eqref{eq:loss-solv} are varied.}
\label{tab:ablation-2}
\begin{ruledtabular}
\begin{tabular}{lc}
Hyperparameters &  $E_\text{int}$ \\
\hline
 This work (Tab.~\ref{tab:hyperparams-solv}) & 7.94 \\
$\lambda_q = \lambda_\sigma = \lambda_\epsilon = 0$ & 13.09 \\
$\lambda_q \neq 0$ &  9.64 \\
$\lambda_\epsilon \neq 0, \lambda_\sigma \neq 0$  & 11.38 \\
$\lambda_\mu = \lambda_\Theta = 0$ & 9.48 \\
\end{tabular}
\end{ruledtabular}
\end{table}

\section{Dataset curation and validation}
\label{si:data}
Table~\ref{tab:data} summarizes all datasets used to train the base and solvation models.
All reference QM (DFT) calculations were performed at the $\omega$B97M-V/def2-TZVPD level of theory in ORCA~\citep{ORCA,ORCA6}.
\begin{table}[hb]
\caption{Distribution of training data. All data is computed or sourced at $\omega$B97M-V/def2-TZVPD. ESP and atomic volume $v$ labels on OMol25 sets were computed in this work from the wavefunctions available in the data record.}
\label{tab:data}
\begin{ruledtabular}
\begin{tabular}{lcccc}
dataset & source &  $n_\text{molecules}$ & $n_\text{conformations}$ & training labels \\
\hline
SPICE2 & OMol25 & 17,347 & 757k & $E, F$, ESP, $v$ \\
GEOM & OMol25 & 79,080 & 2.83M & $E, F$, ESP, $v$ \\
OrbNet Denali & OMol25 & 47,601 & 219k & $E, F$, ESP, $v$ \\
ANI-2x & OMol25 & 32,788 & 3.42M & $E, F$, ESP, $v$ \\
peptide sets & This Work & 163 & 8,403 & $E, F$, ESP, $v$ \\
\hline
water clusters & This Work & 1,706 & 15,306 & $E_\text{int}$, F, $\Delta\mu$, $\Delta\Theta$ \\
peptide clusters & This Work & 10 & 240 & $E_\text{int}$, F, $\Delta\mu$, $\Delta\Theta$ \\
DES370K dimers & OMol25 & 1,635& 223k& $E$ \\
\end{tabular}
\end{ruledtabular}
\end{table}

\subsection{OMol25 vacuum dataset}
To train the base model, we used molecules across four community datasets incorporated in OMol25~\citep{levine2026openmolecules2025omol25},   namely, SPICE2 (PubChem drug-like molecules, DES370K monomers, and dipeptides), GEOM, OrbNet Denali, and ANI-2x. 
Fragmented geometries (disconnected molecular graphs) and conformations with forces per atom larger than 500 kcal/mol/\AA{} were discarded. For GEOM, molecules whose bonded connectivity varied across conformers were also removed. As a result $\approx 22\%$ of the conformations from these OMol subsets were dropped.

To train our models on ESP and volume ratios, we considered $\approx 1$~million conformers of OMol25 for which wavefunctions are available and computed ESP labels with Multiwfn~\citep{multiwfn2012,multiwfn2024} on four Merz-Kollman Fibonacci shells ($1.4, 1.6, 1.8, 2.0\times$ vdW radii, excluding points inside neighboring atomic shells).
Atomic volumes were obtained using MBIS partitioning \citep{mbis2016} of the available electron densities and averaged across all conformers per molecule to a single value per atom. To compute the ratio $v_i = v_i^{\mathrm{eff}}/v_i^{\mathrm{free}}$, we also need free-atom volumes $v_i^{\text{free}}$. We obtained these from isolated-atom calculations at the same level of theory following a similar procedure.
Reference free-atom polarizabilities $\alpha_i^{\mathrm{free}}$ and dispersion coefficients $C_{6,i}^{\mathrm{free}}$ in Eq.~\ref{eq:ts-map} were taken from Ref.~\citenum{chu2004}.

The total molecules were split (80\%/10\%/10\%) (train/validation/test) by molecular identity, matching the Espaloma benchmark split~\citep{espaloma2022} on SPICE2.  We included the DES370K dimer subset of OMol25 (1,635 dimers, 223k conformations) to train the solvation head.

\subsection{Peptide dataset}
As peptide motifs are underrepresented in OMol25, we generated four additional datasets, totaling 163 molecules and 8,403 conformations, each with total energy, force, ESP, and atomic volume-ratio labels. These comprise charged termini (79 molecules, 2,160 conformations), sampled via restrained torsion scans and 300 K MD,  peptide-$\omega$ geometries (10 molecules, 742 conformations), sampled from explicit-water MD to capture solvent-influenced peptide bonds, capped residues (24 molecules, 3,510 conformations) covering all 20 standard amino acids, and zwitterionic tripeptides (50 molecules, 1,991 conformations). A subset of 10 backbone-peptide solutes (240 configurations) was solvated following the protocol described below. 

\subsection{Water cluster dataset}
To generate the solvated cluster data, we considered 1,706 chemically diverse solutes from SPICE2 (1,644 neutral, 62 ionic/zwitterionic). For each solute, 3 conformations and 3 independent solvent snapshots were extracted from 300 K TIP3P MD equilibrations, yielding 15,306 configurations. 
For each configuration, the $n_\text{water} \in 20 \leq 5 N_\text{heavy} \leq 60$ nearest waters were treated quantum mechanically along with the solute, while the remaining $\approx 2,500$ water molecules were represented as TIP3P point charges. The resulting number of water molecules is bound by five times the number of heavy atoms in the solute $5 N_\text{heavy}$.
Three single-point calculations in ORCA~6.1~\citep{ORCA6} were performed to obtain $E_{\text{int}} = E(\text{solute+water}) - E(\text{solute}) - E(\text{water})$ (Fig.~\ref{fig:cluster}), solute forces, and solvent-induced dipole ($\Delta \boldsymbol{\mu}$) and traceless quadrupole ($\Delta \boldsymbol{\Theta}$) shifts between moments of the solute in the water cluster and in vacuum, keeping the solute geometry fixed.

\subsection{Per-dataset test-set accuracy}
\label{si:tests}
We report the validation errors from \gFF{} on the held-out test molecules of each subset in Table~\ref{tab:qm-test}. 

\begin{table}[ht]
\caption{RMSE of the base \gFF{} on energies (kcal/mol, centered per molecule), forces (kcal/mol/\AA, component-wise) and ESP ($10^{-3}\,e$/\AA), and dipole MAE (D), relative to $\omega$B97M-V/def2-TZVPD reference.  95\,\% confidence intervals from random shuffling of the training set are shown in brackets, omitted for the peptide sets because they contain only 2-5 test molecules.}
\label{tab:qm-test}
\begin{ruledtabular}
\begin{tabular}{lrrllcc}
test set & $n_\text{molecules}$ & $n_\text{conformations}$ & \multicolumn{1}{c}{energy} & \multicolumn{1}{c}{force} & ESP & dipole \\
\hline
SPICE2 PubChem & 1,654 & 71,766 & 2.33 [2.23, 2.46] & 6.10 [5.96, 6.26] & 6.75& 0.74 \\
SPICE2 DES monomers & 27 & 1,350 & 1.28 [1.15, 1.41] & 5.35 [5.09, 5.59] & 6.01 & 0.30 \\
SPICE2 dipeptides & 46 & 1,775 & 2.70 [2.47, 2.93] & 5.90 [5.61, 6.16] & 10.0 & 1.29 \\
GEOM & 7,702 & 269,194 & 0.97 [0.93, 1.02] & 2.63 [2.59, 2.68] & 5.45 & 0.64 \\
OrbNet Denali & 3,208 & 16,217 & 2.93 [2.72, 3.18] & 6.93 [6.73, 7.14] & 8.81 & 1.12 \\
ANI-2x & 3,152 & 329,327 & 2.46 [2.31, 2.61] & 7.99 [7.82, 8.16] & 7.24 & 0.46 \\
charged termini & 2 & 40 & 1.74 & 5.58 & 8.67 & 0.95 \\
peptide-$\omega$ & 2 & 176 & 2.66 & 6.21 & 8.91 & 1.26 \\
capped residues & 5 & 750 & 1.75 & 4.91 & 6.74 & 0.65 \\
zwitterionic tripeptides & 2 & 77 & 1.79 & 4.75 & 8.00 & 1.09 \\
\end{tabular}
\end{ruledtabular}
\end{table}

\section{Simulation Details}\label{si:simulation}
All MD simulations were performed in OpenMM~8~\citep{openmm8_2023} using TIP3P water~\citep{Jorgensen1983}, with particle-mesh Ewald (PME) electrostatics and SHAKE/SETTLE constraints on bonds involving hydrogen. 

\paragraph*{Nonbonded interactions:}
Pairwise LJ parameters are obtained from the per-atom predictions using Lorentz-Berthelot combination rules,
\begin{align}
\sigma_{ij} = \frac{\sigma_i + \sigma_j}{2}, \qquad \epsilon_{ij} = \sqrt{\epsilon_i\,\epsilon_j},
\end{align}
for interactions within the solute and between solute and water.
Atom pairs separated by one or two bonds are excluded ($f^\text{C}_{ij} = f^\text{LJ}_{ij} = 0$ in Eq.~\eqref{eq:mm-energy-expanded}).
Atom pairs separated by three bonds are scaled by $f^\text{C}_{ij} = 1/1.2$ and $f^\text{LJ}_{ij} = 1/2$, following the Amber convention, whereas both $f^\text{C}_{ij} = f^\text{LJ}_{ij} = 1$ for all other pairs.

\paragraph*{Hydration free energies for FreeSolv:}
Hydration free energies in Eq.~\ref{eq:hydration-free-energy} were simulated in TIP3P explicit water following the standard FreeSolv protocol~\citep{Matos2017freesolv} in OpenMM 8~\citep{openmm8_2023}  and calculated with \texttt{openmmtools}.

\end{document}